\documentclass[twocolumn]{aastex701}
\usepackage[horizontal=false,skipempty=true]{credits}

\newcommand{\Gaia}{\textit{Gaia}}

\usepackage{booktabs}
\usepackage{graphicx}
\usepackage{caption}
\usepackage{rotating}
\usepackage{placeins}
\usepackage{amsmath}
\usepackage{lipsum}
\usepackage{afterpage}

\defcitealias{Escorza23}{E23}

\begin{document}

\title{Hidden in Plain Sight III: SHARK-VIS eats the neutron star in 56~UMa}

\author[0000-0003-2431-981X]{D. M. Rowan}\thanks{NHFP Hubble Fellow}
\email{dmrowan@berkeley.edu}
\affiliation{Department of Astronomy, University of California, Berkeley, CA 94720, USA}

\author[0000-0003-2377-9574]{Todd A. Thompson}
\affiliation{Department of Astronomy, The Ohio State University, 140 West 18th Avenue, Columbus, OH, 43210, USA}
\affiliation{Center for Cosmology and Astroparticle Physics, The Ohio State University, 191 W. Woodruff Avenue, Columbus, OH, 43210, USA}
\affiliation{Department of Physics, The Ohio State University, Columbus, Ohio, 43210, USA}
\email{thompson.1847@osu.edu}

\author[0000-0001-6017-2961]{C. S. Kochanek}
\email{kochanek.1@osu.edu}
\affiliation{Department of Astronomy, The Ohio State University, 140 West 18th Avenue, Columbus, OH, 43210, USA}
\affiliation{Center for Cosmology and Astroparticle Physics, The Ohio State University, 191 W. Woodruff Avenue, Columbus, OH, 43210, USA}
\affiliation{Center for Computational Astrophysics, Flatiron Institute, 162 Fifth Avenue, New York, NY 10010, USA}

\author[0000-0002-0983-8040]{Fernando Pedichini}
\email{fernando.pedichini@inaf.it}
\affiliation{INAF - Osservatorio Astronomico di Roma, Via Frascati 33, 00078, Monte Porzio Catone, Italy}
\affiliation{ADONI - Italian National Institute for Adaptive Optics}

\author[0000-0001-9539-2112]{Gianluca Li Causi}
\email{gianluca.licausi@inaf.it}
\affiliation{INAF - Osservatorio Astronomico di Roma, Via Frascati 33, 00078, Monte Porzio Catone, Italy}
\affiliation{ADONI - Italian National Institute for Adaptive Optics}

\author[0009-0003-7811-1683]{Piero Vaccari}
\email{piero.vaccari@inaf.it}
\affiliation{INAF - Osservatorio Astronomico di Roma, Via Frascati 33, 00078, Monte Porzio Catone, Italy}
\affiliation{ADONI - Italian National Institute for Adaptive Optics}

\author[0000-0002-2264-8698]{Roberto Piazzesi}
\email{roberto.piazzesi@inaf.it}
\affiliation{INAF - Osservatorio Astronomico di Roma, Via Frascati 33, 00078, Monte Porzio Catone, Italy}
\affiliation{ADONI - Italian National Institute for Adaptive Optics}

\author[0000-0003-4679-4072]{Daniele Fasano}
\email{daniele.fasano@inaf.it}
\affiliation{INAF - Osservatorio Astronomico di Roma, Via Frascati 33, 00078, Monte Porzio Catone, Italy}

\author[0000-0003-3504-5316]{Benjamin J. Fulton}
\email{bjfulton@ipac.caltech.edu}
\affiliation{NASA Exoplanet Science Institute/Caltech-IPAC, California Institute of Technology, Pasadena, CA 91125, USA}

\author[0000-0002-0531-1073]{Howard Isaacson}
\email{hisaacson@berkeley.edu}
\affiliation{Department of Astronomy, University of California, Berkeley, CA 94720, USA}

\correspondingauthor{D. M. Rowan (dmrowan@berkeley.edu)}

\begin{abstract}

56~UMa is a nearby ($\sim 170$~pc) red giant star with moderate barium enhancement and evidence of $s$- and $r$-process enhancement in a long-period ($\sim 45$~yr) binary. The companion has been previously suggested to be a compact object, either a massive white dwarf or a neutron star. We use SHARK-VIS on the Large Binocular Telescope to directly resolve the binary for the first time, revealing a main sequence companion at the expected angular separation. We jointly model the spectroscopic and astrometric orbit with a constraint on the projected angular separation from SHARK-VIS. We also model the spectral energy distribution using the broadband photometry and $V$- and $R$-band flux ratio measurements from SHARK-VIS. Both are consistent with a $\sim 3.5\ M_\odot$ red giant with a $\sim 1.2\ M_\odot$ main sequence companion. We find no evidence for a hierarchical system containing a white dwarf, so the origin of the unusual abundance pattern remains elusive. 

\end{abstract}



\section{Introduction} \label{sec:Intro}

The total number of neutron stars (NSs) in the Milky Way is $10^8$--$10^9$ \citep{Diehl06} based on the core-collapse supernova rate, but only $\sim 4800$ are observed. The majority are detected as young, isolated radio pulsars \citep{Manchester05}, plus $\sim 300$ compact, accreting X-ray binaries \citep{Fortin24}. Outside of the Galaxy, there have been four NS--black hole mergers and two NS--NS mergers detected by gravitational wave observatories \citep{Abbott17, Abbott20, LIGO26}. The larger population of quiescent NSs in the Milky Way remains undetected. 

The majority of massive stars are born in binary systems \citep{Moe17}, and most become NSs in core-collapse supernovae. The explosion typically unbinds the binary and we expect $\sim 90\%$ to be free-floating and $\sim 10\%$ to be in binaries \citep{Renzo19}. In recent years, several candidates have been proposed based on photometric and spectroscopic observations \citep[e.g.,][]{Mazeh22, Yi22, Lin23}, though many of these are more likely to be massive white dwarfs \citep[e.g.,][]{Rowan24, Tucker25}. \Gaia{} astrometry has also been used to detect $\sim 20$ star+NS binary candidates in au-scale orbits \citep{ElBadry24_NS} in the third data release, and with the fourth \Gaia{} data release $\gtrsim 300$ may be detectable \citep{Chawla26}.

56~UMa is a nearby ($\sim 170$~pc), long-period ($\sim 45$~yr) binary \citep{Griffin08}.  \citet{Escorza23} (hereafter \citetalias{Escorza23}) combined existing radial velocities (RVs) with \Gaia{}/\textit{Hipparcos} proper motion differences to obtain a secondary mass estimate of $M_2 = 1.3\ M_\odot$. Such a star is not observed spectroscopically, so \citetalias{Escorza23} proposed that the companion must be either a massive white dwarf (WD) or a neutron star, favoring the NS interpretation. 

Since 56~UMa is $V\approx 5$~mag, it was a common target of early spectroscopic studies and was first characterized as a barium star by \citet{Pilachowski77}, and its abundances have been refined in a number of subsequent works \citep[e.g.,][]{Sneden81, FernandezVillacanas90}. \citetalias{Escorza23} present the most up-to-date abundance profile for 14 elements using high-resolution spectra collected by \citet{Jorissen19}, and find that 56~UMa is moderately $s$-process enhanced, has moderate Ba enhancement, but also has an unexpected $r$-process enhancement ($\rm{[Eu/Fe]} = 0.23\pm0.32$, $\rm{[Gd/Fe]} = 0.35\pm0.21$). AGB pollution can produce a mixed $s$+$r$ process abundance pattern, but this is only expected at low metallicity \citep{Karinkuzhi21}, and 56~UMa has a Solar metallicity.

The challenges of explaining the abundance pattern with pollution from an asymptotic giant branch (AGB) star that leaves behind a $\sim 1.3\ M_\odot$ WD companion led \citetalias{Escorza23} to prefer an alternative scenario where the companion is instead a neutron star. The abundance pattern is still difficult to explain, since any accreted supernova ejecta or accreted AGB material would be dragged to the interior on a convective turnover timescale, reducing the surface abundance pattern \citep{Hirai18}. 

Direct imaging and interferometry present a resource-efficient strategy for characterizing stars with unseen massive companions \citep[e.g.,][]{Frost22, Rowan25, Rowan26}. Here we present high-contrast imaging of 56~UMa with SHARK-VIS \citep{Pedichini22, Pedichini24} on the Large Binocular Telescope \citep{Hill10}. We detect a luminous companion at the expected separation, ruling out a neutron star  or a massive WD companion (\S\ref{sec:shark}). We model the RV and astrometric orbit with the additional constraint from the observed projected angular separation (\S\ref{sec:orbit}) and the broadband spectral energy distribution (\S\ref{sec:sed}). We find that the companion is best described as a single $1.2 M_\odot$ main sequence star and place limits on the presence of a white dwarf elsewhere in the system in \S\ref{sec:wd_tertiary}.  Section~\ref{sec:discuss} summarizes our conclusions.

\section{SHARK-VIS Observations} \label{sec:shark}

We observed 56~UMa with SHARK-VIS \citep{Pedichini22, Pedichini24} on UT 2026 April 9. SHARK-VIS is a 400--1000~nm high-contrast optical imager that uses the SOUL Extreme Adaptive Optics (ExAO) system \citep{Pina16} of the Large Binocular Telescope (LBT). The angular resolution of $\sim 15$~mas at 550~nm is well suited to characterizing 56~UMa, which has an expected companion separation of $\sim 100$~mas based on the spectroscopic orbit. SHARK-VIS adopts a fast imaging approach with short integrations of a few milliseconds so that atmospheric turbulence distortions are frozen in each exposure \citep{Stangalini16}. We search for faint companions by recentering and stacking the frames to avoid smearing the point-spread function (PSF). The frame sequence is cleaned of detector signatures by the SHARK-VIS custom pipeline (DReAMS, Li~Causi, in preparation), which performs a standard dark subtraction followed by frame-by-frame removal of the dynamical column-amplifier noise measured using the masked pixels surrounding the field of view. The frames are then registered to the Gaussian fit peak of the PSF cores, numerically de-rotated to the sky orientation, and finally averaged, usually after selecting the best frames based on the peak amplitude and sharpness.

\begin{figure*}
    \centering
    \includegraphics[width=0.8\linewidth]{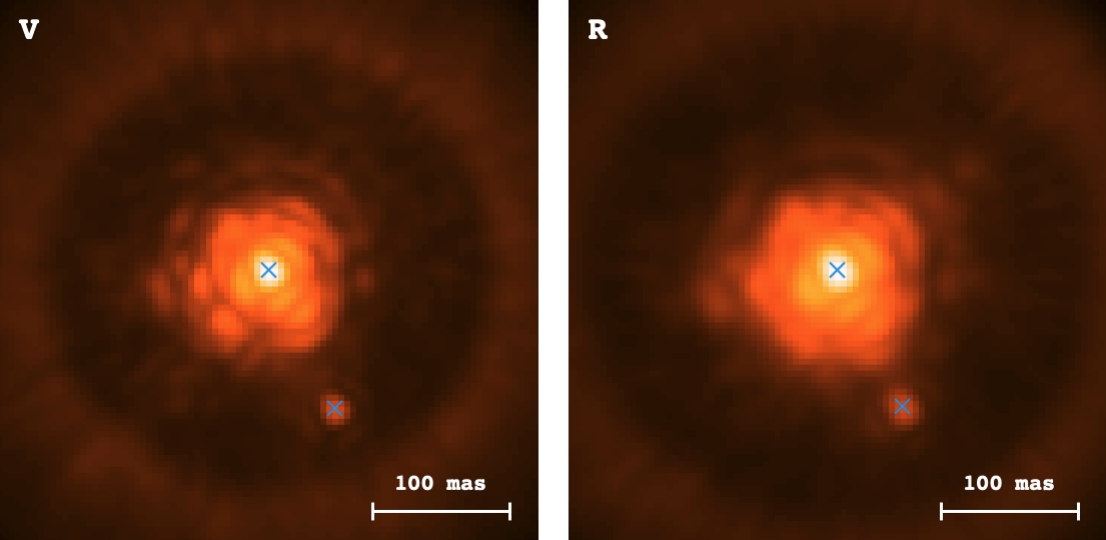}
    \caption{Averaged $V$ (left) and $R$ (right) band SHARK-VIS images after best-frames selection (\S\ref{sec:shark}). The positions of the primary (center) and the companion (lower right)
    are marked with crosses.}
    \label{fig:sharkimage}
\end{figure*}

We observed 56~UMa in the $V$- and $R$-bands, which have effective wavelengths of $500$~nm and $620$~nm, respectively. A luminous companion is visible in the stacked image even before selecting the best frames. We measure the projected angular separation and flux ratio following the Bayesian modeling approach described in \citet{Rowan25}. Figure \ref{fig:sharkimage} shows the final $V$- and $R$-band images and marks the position of the companion. We measure a projected angular separation of $111.9\pm0.2$~mas in the $V$-band and a flux ratio of $0.00721\pm0.00013$. Table \ref{tab:shark} reports the parameters of the SHARK-VIS observations and the properties of the detected companion.

Based on the magnitude and flux ratio, we estimate the companion is intrinsically a $G\approx 10.2$ star. If we search \Gaia{} DR4 \citep{GaiaCollaboration26} in a $2^\circ$ cone centered on 56~UMa,
we find that there are approximately $7.7$ stars per deg$^{2}$ with $G \leq 10.2$. This implies a chance alignment probability of $\approx 4\times10^{-7}$ within the $0\farcs79 \times 0\farcs79$ area of the SHARK-VIS image. It is therefore far more likely that the SHARK-VIS source is a bound companion than the chance alignment of a background star. A second SHARK-VIS observation at a later epoch could be used to confirm their association. 

\newcommand{\tablecaptiontext}{Description of the SHARK-VIS observation setup and the results of the image modeling. \label{tab:shark}}
\begin{deluxetable}{lcc}[t]
\tablecaption{\tablecaptiontext}
\tablehead{
\colhead{Parameter} & \colhead{$V$} & \colhead{$R$}
}
\startdata
UT date & 2026 April 9 & 2026 April 9 \\
Pixel scale (mas pix$^{-1}$) & 4.39 & 4.39 \\
Filter & $V$ & $R$ \\
Obs.\ time (s) & 3600 & 3600 \\
DIT (ms) & 0.9 & 0.9 \\
Frames selected (\%) & 1.3 & 1.3 \\
Eff.\ exp.\ time (s) & 10.5 & 10.5 \\
Separation (mas) & $111.9\pm0.2$ & $110.4\pm0.2$ \\
Flux ratio ($\times10^{-3}$) & $7.21\pm0.13$ & $6.67\pm0.18$ \\
$\Delta m$ (mag) & $5.36\pm0.02$ & $5.44\pm0.03$ \\
\enddata
\end{deluxetable}

\section{Binary Orbit} \label{sec:orbit}

\begin{figure*}[t]
    \centering
    \includegraphics[width=\linewidth]{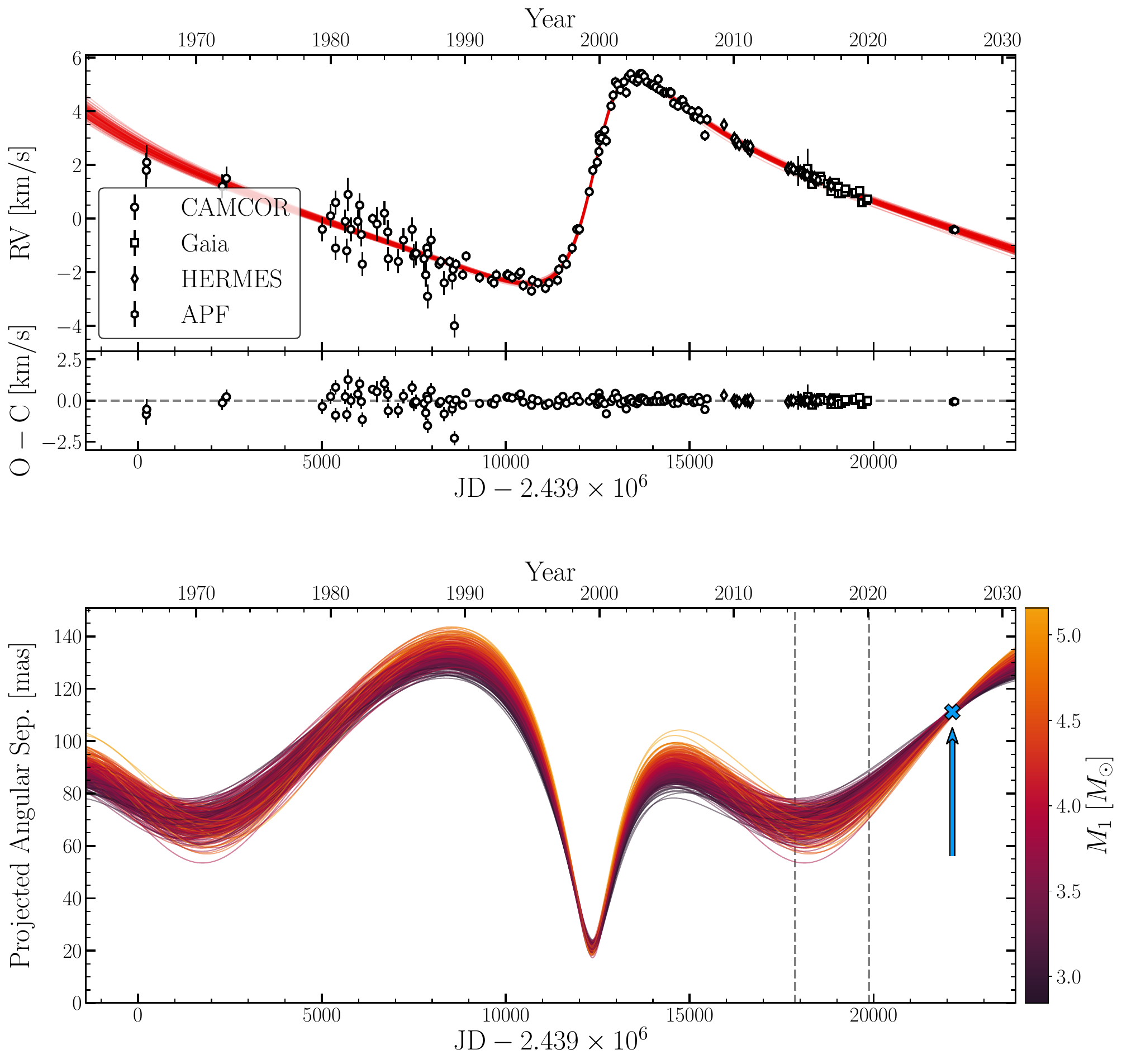}
    \caption{The upper and lower panels show the radial velocities and component separations as a function of time. The per-instrument radial velocity offsets have been subtracted. In both panels, the curves show random samples from the MCMC orbital model posteriors color-coded by the mass of the primary. The upper radial velocity panel also shows the model residuals. The lower astrometric panel shows the SHARK-VIS measurement (the point indicated by the arrow) and the time period covered by the 
    \Gaia{} DR4 astrometry (dashed gray lines).}
    \label{fig:rv_orbit}
\end{figure*}

\renewcommand{\tablecaptiontext}{Radial velocities used in the orbit fit (Figure \ref{fig:rv_orbit}). The full table is available as supplemental material. \label{tab:rvs}}
\begin{deluxetable*}{crrcc}[t]
\tablecaption{\tablecaptiontext}
\tablehead{
\colhead{JD$-$2400000} & \colhead{RV} & \colhead{$\sigma_{\rm RV}$} & \colhead{Instrument} & \colhead{Reference} \\
\colhead{} & \colhead{km s$^{-1}$} & \colhead{km s$^{-1}$} & \colhead{} & \colhead{}
}
\startdata
39228.91 & $1.8\phantom{00}$ & $0.63\phantom{0}$ & CAMCOR & Griffin (2008) \\
39238.88 & $2.1\phantom{00}$ & $0.63\phantom{0}$ & CAMCOR & Griffin (2008) \\
41295.27 & $1.2\phantom{00}$ & $0.45\phantom{0}$ & CAMCOR & Griffin (2008) \\
\multicolumn{1}{c}{\vdots} & $\phantom{0.}$\makebox[0.5em][c]{$\vdots$}$\phantom{00}$ & $\phantom{0.}$\makebox[0.5em][c]{$\vdots$}$\phantom{00}$ & \multicolumn{1}{c}{\vdots} & \multicolumn{1}{c}{\vdots} \\
54933.49 & $2.808$ & $0.064$ & HERMES & Jorissen et al. (2019) \\
55200.74 & $2.284$ & $0.047$ & HERMES & Jorissen et al. (2019) \\
55217.66 & $2.304$ & $0.047$ & HERMES & Jorissen et al. (2019) \\
\multicolumn{1}{c}{\vdots} & $\phantom{0.}$\makebox[0.5em][c]{$\vdots$}$\phantom{00}$ & $\phantom{0.}$\makebox[0.5em][c]{$\vdots$}$\phantom{00}$ & \multicolumn{1}{c}{\vdots} & \multicolumn{1}{c}{\vdots} \\
56949.93 & $1.26\phantom{0}$ & $0.56\phantom{0}$ & Gaia & Gaia DR4 \\
57203.23 & $1.28\phantom{0}$ & $0.50\phantom{0}$ & Gaia & Gaia DR4 \\
57203.31 & $1.35\phantom{0}$ & $0.73\phantom{0}$ & Gaia & Gaia DR4 \\
\multicolumn{1}{c}{\vdots} & $\phantom{0.}$\makebox[0.5em][c]{$\vdots$}$\phantom{00}$ & $\phantom{0.}$\makebox[0.5em][c]{$\vdots$}$\phantom{00}$ & \multicolumn{1}{c}{\vdots} & \multicolumn{1}{c}{\vdots} \\
61154.80 & $0.15\phantom{0}$ & $0.10\phantom{0}$ & APF & This work \\
61184.81 & $0.17\phantom{0}$ & $0.10\phantom{0}$ & APF & This work \\
61215.69 & $0.14\phantom{0}$ & $0.10\phantom{0}$ & APF & This work \\
\enddata
\end{deluxetable*}

With a radial velocity orbit alone, only the minimum companion mass $M_2$ can be measured, given an estimate of the primary mass $M_1$. By adding in a single measurement of the projected angular separation, the relation between $M_2$ and $M_1$ can be measured directly \citep{Rowan25}. With an additional measurement of the angular separation, or an external constraint on the inclination from the astrometric orbit, the two masses can be measured dynamically. Here we combine archival RVs, the measured SHARK-VIS separation, and \Gaia{} astrometry to measure $M_1$ and $M_2$.

56~UMa was first observed spectroscopically at Lick Observatory \citep{Campbell28} in 1918--1923 and later at Haute-Provence Observatory \citep{DeMedieros04} and Moscow \citep{Rastorgouev90} in 1986/87. \citet{Griffin08} presented CAMCOR radial velocities from an extensive 42-year monitoring campaign that makes up the bulk of the archival RV observations. We also include RVs from the High Efficiency and Resolution Mercator Echelle Spectrograph \citep[HERMES,][]{Raskin11} obtained by \citet{Jorissen19}. 

\Gaia{} DR4 \citep{GaiaCollaboration26} includes 33 epoch RVs from the radial velocity spectrometer (RVS), which operates in the near IR around the calcium triplet \citep{Cropper18}. We remove three epochs that were flagged as outliers in {\tt outlier\_status}. Finally, we also obtained three additional high-resolution ($R \approx 120{,}000$) spectra with the Automated Planet Finder (APF) Levy spectrograph on the Lick Observatory 2.4~m telescope \citep{Vogt14} to increase the spectroscopic baseline. The observations used the $0\farcs 5 \times 8\farcs 0$ Decker-N slit and cover a wavelength range of 3730--10{,}206~\AA{}. We did not use the iodine cell, and used the California Planet Survey pipeline \citep{Howard10} to obtain wavelength-calibrated one-dimensional spectra. We apply a barycentric correction with {\tt barycorrpy} \citep{Kanodia18} and derive RVs by cross-correlating each order with a synthetic spectrum generated with {\tt Korg} \citep{Wheeler23} and the spectroscopic parameters from \citetalias{Escorza23}. We measure the cross-correlation function independently for each order, excluding those affected by telluric features, and combine them following \citet{Zucker03}. We use an uncertainty floor of $0.1$~km/s on the APF RVs. Table \ref{tab:rvs} reports the RV measurements used in the fit and their uncertainties. The full table is available as part of the supplemental material.

We jointly model the orbit using the epoch RVs, SHARK-VIS separation, \Gaia{} DR4 astrometry, and \textit{Hipparcos} astrometry. Each dataset contributes one term to the log-likelihood
\begin{equation}
    \ln \mathcal{L} = \ln \mathcal{L}_{\mathrm{RV}} + \ln \mathcal{L}_{\mathrm{sep}} + \ln \mathcal{L}_{\rm{Gaia}} + \ln \mathcal{L}_{\rm{HGCA}}.
\end{equation}
\noindent The first term comes from the radial velocities, which we model as 
\begin{equation}
    \mathrm{RV}(t) = \gamma + K [\cos(\omega + f) + e \cos\omega],
\end{equation}
\noindent where $\gamma$ is the center-of-mass velocity, $K_1$ is the radial velocity semi-amplitude, $f$ is the true anomaly, $\omega$ is the argument of periastron, and $e$ is the orbital eccentricity. The true anomaly is related to the orbital period, $P$, and periastron time, $T_0$, through Kepler's equation,
\begin{equation}
    E - e \sin E = \frac{2\pi (t - T_0)}{P},
\end{equation}
\noindent where $E$ is the eccentric anomaly,
\begin{equation}
    \cos E = \frac{e + \cos f}{1+e \cos f}.
\end{equation}
\noindent The log-likelihood for the radial velocity observations is 
\begin{multline}
    \ln \mathcal{L}_{\text{RV}} = -\frac{1}{2} \sum_i \Bigg[
    \frac{\left(\text{RV}_{\text{pred}}(t_i) + \delta_{k(i)} - \text{RV}_i\right)^2}{\sigma_{\text{RV},i}^2 + s^2} \\
    + \ln \left(2\pi(\sigma_{\text{RV},i}^2 + s^2)\right)\Bigg],
\end{multline}
\noindent where $s$ is the stellar jitter and $\delta_k$ is the per-instrument RV offset. 

The projected angular separation can be written in terms of these elements as
\begin{equation}
    \Delta \theta = \frac{a}{d} \frac{1-e^2}{1+e \cos f}\sqrt{1 - \sin^2 i \sin^2 (f+\omega)},
\end{equation}
\noindent where $d$ is the distance, $a$ is the semi-major axis, and $i$ is the orbital inclination \citep{Tremaine23}. 

The log-likelihood for the projected separation is
\begin{equation}
    \ln \mathcal{L}_{\mathrm{sep}} = -\frac{1}{2} \left[
    \frac{(\Delta\theta_{\text{pred}}(t_{\text{SV}}) - \Delta\theta)^2}{\sigma_{\Delta\theta}^2}
    + \ln (2\pi\sigma_{\Delta\theta}^2)\right],
\end{equation}
where $t_{\rm{SV}}$ is the time of the SHARK-VIS observation. We average the $V$- and $R$-band separations and treat them as a single measurement with $\sigma_{\Delta \theta}=0.75$~mas. We find that the resulting orbit posteriors are unchanged if we instead use the $V$- or the $R$-band separation. 

The \Gaia{} astrometry measures the motion of the photocenter, which is not the same as the position of the giant when the companion is a luminous star. The photocenter orbit semi-major axis is 
\begin{equation}
    a_0 = \frac{a}{d} \left(\frac{q}{1+q} - \frac{f_G}{1+f_G}\right), 
\end{equation}
\noindent where $q=M_2 / M_1$ and $f_G=F_{G,2} / F_{G,1}$ is the $G$-band flux ratio. The one-dimensional along-scan measurements are modeled as 
\begin{equation}
    \begin{split}
        \eta = {} & \left(\Delta\alpha^*_0 + \mu_{\alpha^*} t_G\right)\sin\psi
                    + \left(\Delta\delta_0 + \mu_\delta t_G\right)\cos\psi
                    + \varpi\,\Pi \\
                  & + \left(BX + GY\right)\sin\psi
                    + \left(AX + FY\right)\cos\psi,
    \end{split}
    \label{eq:alongscan}
\end{equation}
\noindent where $t_G$ is the time since the \Gaia{} DR4 reference epoch, ($\Delta\alpha^*_0$ and $\Delta\delta_0$) is the position at the \Gaia{} DR4 reference epoch, ($\mu_{\alpha^*}$, $\mu_\delta$) is the proper motion, $\varpi$ is the parallax, $\Pi$ is the \Gaia{}-provided parallax factor based on the spacecraft position and orientation, and $\psi$ is the scan angle. The orbit is parameterized through the Thiele--Innes elements, $A, B, F, G$,
\begin{equation}
    \begin{split}
        A &= a_0\left(\cos\omega\cos\Omega - \sin\omega\sin\Omega\cos i\right) \\
        B &= a_0\left(\cos\omega\sin\Omega + \sin\omega\cos\Omega\cos i\right) \\
        F &= -a_0\left(\sin\omega\cos\Omega + \cos\omega\sin\Omega\cos i\right) \\
        G &= -a_0\left(\sin\omega\sin\Omega - \cos\omega\cos\Omega\cos i\right),
    \end{split}
    \label{eq:thieleinnes}
\end{equation}
\noindent where $\Omega$ is the longitude of the ascending node and $X$ and $Y$ are 
\begin{equation}
    \begin{split}
        X &= \cos E - e \\
        Y &= \sqrt{1-e^2}\,\sin E.
    \end{split}
    \label{eq:XY}
\end{equation}
\noindent The log-likelihood for the \Gaia{} measurements is 
\begin{multline}
    \ln \mathcal{L}_{\rm{Gaia}} = -\frac{1}{2} \sum_i \Bigg[
    \frac{\left(\eta_{\text{pred}}(t_i) - \eta_i\right)^2}{\sigma_{\eta,i}^2 + \sigma_{\rm{ast}}^2} \\
    + \ln \left(2\pi(\sigma_{\eta,i}^2 + \sigma_{\rm{ast}}^2)\right)\Bigg],
\end{multline}
\noindent where $\sigma_{\rm{ast}}$ is the estimated astrometric jitter. Finally, we also include the proper motion constraints from the \textit{Hipparcos}-\Gaia{} catalog of accelerations \citep[HGCA,][]{Brandt21_HGCA}, following the methodology of {\tt orvara} \citep{Brandt21}. HGCA reports the proper motions from \textit{Hipparcos} \citep{vanLeeuwen07} and the proper motion from the difference between the \textit{Hipparcos} and \Gaia{} positions. This gives a final term
\begin{equation}
    \ln \mathcal{L}_{\rm{HGCA}} = \ln \mathcal{L}_{\rm{H}} + \ln \mathcal{L}_{\rm{HG}},
\end{equation}
where the first term comes from the proper motion during the \textit{Hipparcos} mission
\begin{equation}
    \begin{split}
        \ln\mathcal{L}_{\rm H} = -\frac{1}{2}\Big[
            &\left(\boldsymbol{\mu}_{\rm H}-\boldsymbol{\mu}_{\rm H,m}\right)^T
            C_{\rm H}^{-1}
            \left(\boldsymbol{\mu}_{\rm H}-\boldsymbol{\mu}_{\rm H,m}\right) \\
            &+ \ln\det\left(2\pi C_{\rm H}\right)\Big],
    \end{split}
\end{equation}
and the second comes from the relative \textit{Hipparcos}--\Gaia{} proper motion
\begin{equation}
    \begin{split}
        \ln\mathcal{L}_{\rm HG} = -\frac{1}{2}\Big[
            &\left(\boldsymbol{\mu}_{\rm HG}-\boldsymbol{\mu}_{\rm HG,m}\right)^T
            C_{\rm HG}^{-1}
            \left(\boldsymbol{\mu}_{\rm HG}-\boldsymbol{\mu}_{\rm HG,m}\right) \\
            &+ \ln\det\left(2\pi C_{\rm HG}\right)\Big],
    \end{split}
\end{equation}
\noindent where $\boldsymbol{\mu}$ is the observed proper motion which includes the orbit and $\boldsymbol{\mu}_{\rm{m}}$ is the predicted proper motion from both the intrinsic motion of the system ($\mu_{\alpha^*},\mu_\delta$) and the average orbital motion over the duration of \textit{Hipparcos} ($\boldsymbol{\mu}_{\rm H,m}$) or over the gap between \textit{Hipparcos} and \Gaia{} ($\boldsymbol{\mu}_{\rm HG,m}$). The covariance matrices for the proper motion uncertainties are given by $C_{\rm{H}}$ and $C_{\rm{HG}}$. 

We use Markov chain Monte Carlo (MCMC) with {\tt emcee} \citep{ForemanMackey13} to sample over sixteen parameters. The first nine are standard orbital parameters, $K_1$, $P$, $\gamma$, $\sqrt{e} \cos \omega$, $\sqrt{e} \sin \omega$, $\phi_0 = 2\pi T_0 / P$, $\cos i$, $\Omega$, and $a$, all of which have uniform priors. We also sample over the distance, which uses a uniform prior, and the flux ratio in the $G$-band, which uses a Gaussian prior on the SHARK-VIS $V$-band flux ratio $f_V$ of $\mathcal{N}(f_V, 0.2f_V)$. We include instrumental RV-offset parameters $\delta_{\rm{HERMES}}$, $\delta_{\rm{Gaia}}$, and $\delta_{\rm{APF}}$, measured relative to the CAMCOR RVs, all with a Gaussian prior $\mathcal{N}(0.0, 1.5\ \rm{km}\ s^{-1})$. The CAMCOR offset is fixed at $\delta_{\rm{CAMCOR}}\equiv 0$. Finally, we fit for the spectroscopic jitter, $\ln s$ with a uniform prior from $-10$ to zero where $s$ has units of $\rm{km}\ s^{-1}$, and the astrometric jitter $\sigma_{\rm{ast}}$. Instead of also sampling over the position and proper motions, we marginalize over them for each iteration. 

\begin{figure*}
    \centering
    \includegraphics[width=\linewidth]{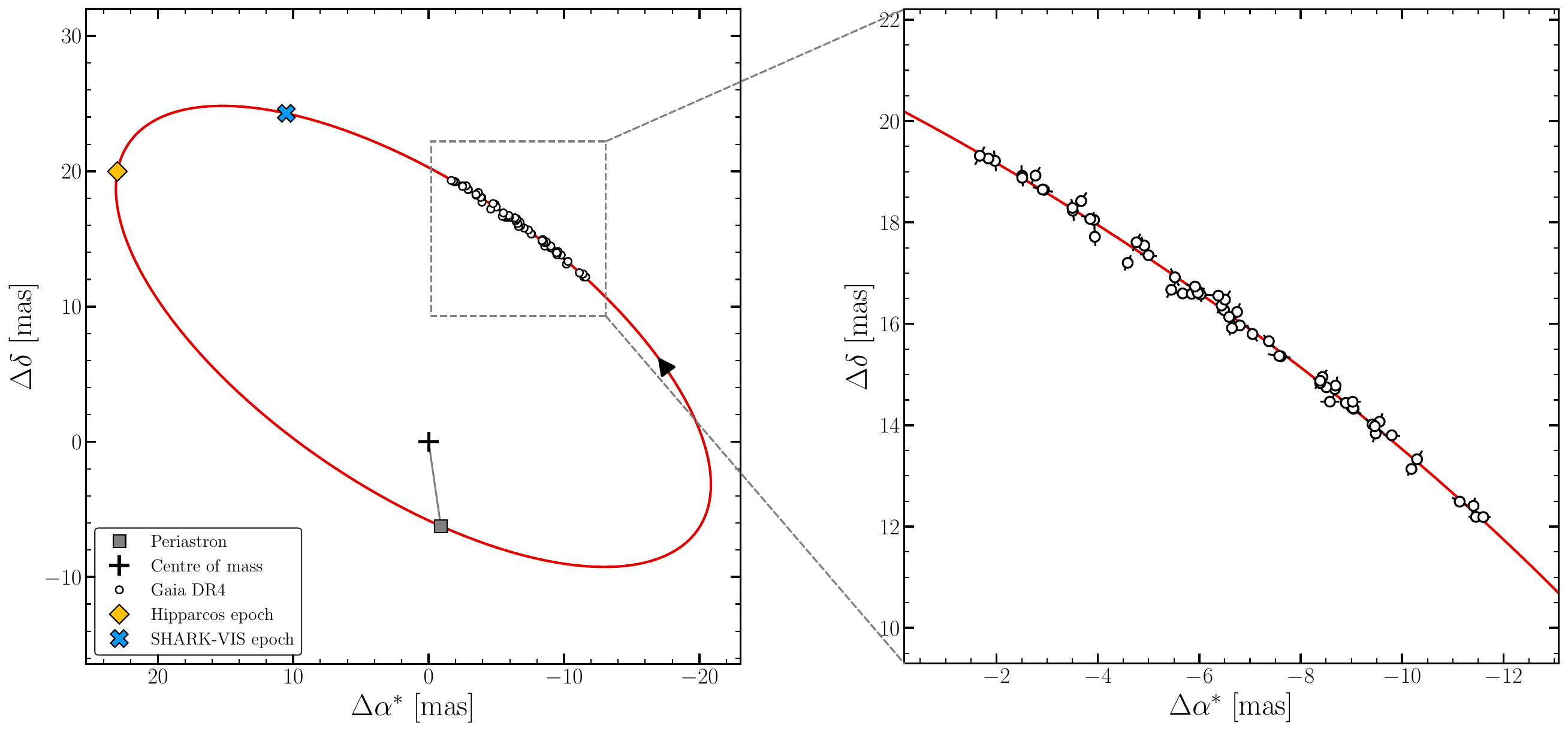}
    \caption{The left panel shows the sky-projected astrometric orbit with the model parallax and proper motion removed. The right panel shows an enlarged view of the orbital phases with \Gaia{} data. Although they supply different types of astrometric information, the \textit{Hipparcos} and SHARK-VIS epochs are marked to illustrate why they add further constraints on the orbit. The center of mass is marked by a cross and it is connected by a line to a square marking the periastron of the red giant. The black triangle shows the direction of the orbit. }
    \label{fig:sky_orbit}
\end{figure*}

We use 60 walkers and run the chains for $100{,}000$ iterations, removing the first $10{,}000$ as burn-in. The resulting chains have a Gelman--Rubin \citep{Gelman92} $\hat{R} < 1.01$ for all parameters and an integrated autocorrelation time $\tau < N / 100$, where $N$ is the number of iterations after burn-in. Figure \ref{fig:rv_orbit} shows the RV orbit and projected angular separation and Figure \ref{fig:sky_orbit} shows the sky-projected orbit.
The \Gaia{} data were obtained near apocenter and there is a subtle curvature in the observations, but 56~UMa is not flagged as having any deviation from a single-star astrometric solution in the \Gaia{} non-single-stars catalog.

\begin{figure*}
    \centering
    \includegraphics[width=\linewidth]{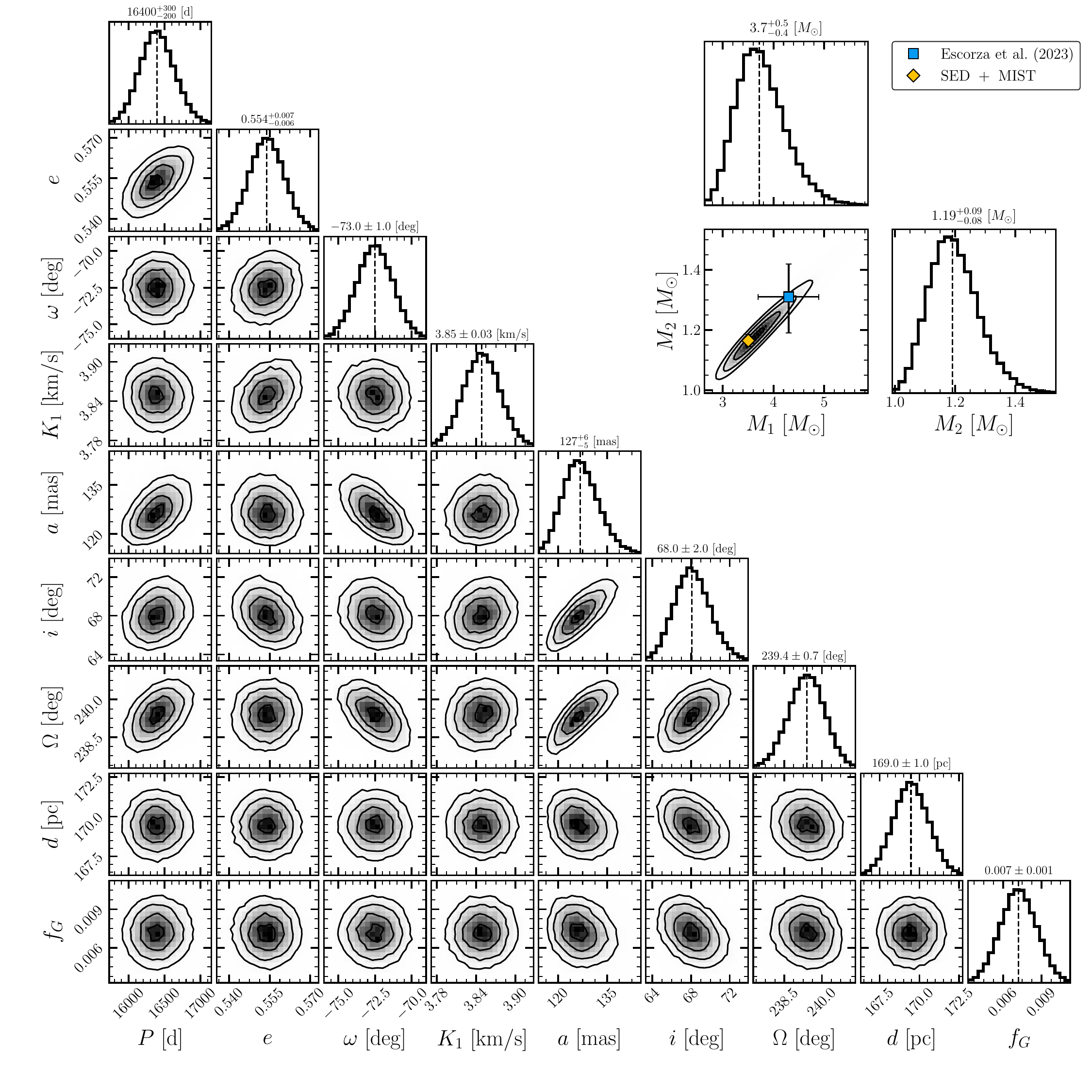}
    \caption{MCMC posteriors for the joint fit to the RVs, projected angular separation measurement, and astrometry. The median and $1\sigma$ uncertainties of all parameters are reported in Table \ref{tab:system_parameters}. The upper right shows the derived posteriors on $M_1$ and $M_2$ from the orbit fit. The blue marker shows the mass estimate from \citetalias{Escorza23}, and the yellow marker shows our SED mass measurements from \S\ref{sec:sed}, which agree with the dynamical result.}
    \label{fig:shark_corner}
\end{figure*}

Figure \ref{fig:shark_corner} shows the MCMC posteriors and Table \ref{tab:system_parameters} reports the median and $1\sigma$ uncertainties for the sampled parameters. The orbital period and orbital eccentricity agree with the values reported in \citetalias{Escorza23} at the $\sim 1\sigma$ level. The combination of the spectroscopic orbit, astrometric orbit, and SHARK-VIS measurement of the projected angular separation allows the masses to be measured dynamically. We find $M_1 = 3.7^{+0.5}_{-0.4}\ M_\odot$ and $M_2 = 1.19^{+0.09}_{-0.08}\ M_\odot$, which are consistent with the estimates of \citetalias{Escorza23} at the $\sim 1\sigma$ level. Unsurprisingly, we find that the flux ratio is unconstrained by the astrometric observations, given the sparse orbital coverage, and the posterior on the flux ratio $f_G$ is consistent with the prior. 

\renewcommand{\tablecaptiontext}{Properties of the 56~UMa system. The top section reports the results from the joint fit to the RVs (Table \ref{tab:rvs}) and the SHARK-VIS separation. We adopt literature values of the effective temperature, surface gravity, and metallicity from \citetalias{Escorza23}, the distance from \citet{BailerJones21}, and extinction from {\tt mwdust} \citep{Bovy16}. We fit the broadband photometry with a two-star spectral energy distribution (SED) model, and combine the SED model and orbit fit with MIST to estimate the system parameters.\label{tab:system_parameters}}
\begin{deluxetable}{lccc}[t]
\tablecaption{\tablecaptiontext}
\tablehead{\colhead{Parameter} & & \multicolumn{2}{c}{Value}}
\startdata
\multicolumn{4}{c}{\textit{Orbit (RV + SHARK-VIS + Gaia DR4 + HGCA)}} \\
\hline
\rlap{$P$ (d)} & & \multicolumn{2}{c}{$16396^{+248}_{-239}$} \\
\rlap{$e$} & & \multicolumn{2}{c}{$0.554^{+0.007}_{-0.006}$} \\
\rlap{$\omega$ (deg)} & & \multicolumn{2}{c}{$287.5^{+1.2}_{-1.2}$} \\
\rlap{$i$ (deg)} & & \multicolumn{2}{c}{$68.1^{+1.9}_{-1.8}$} \\
\rlap{$\Omega$ (deg)} & & \multicolumn{2}{c}{$239.4^{+0.7}_{-0.7}$} \\
\rlap{$T_{\rm peri}$ (JD)} & & \multicolumn{2}{c}{$2467928^{+252}_{-240}$} \\
\rlap{$K_1$ (km\,s$^{-1}$)} & & \multicolumn{2}{c}{$3.848^{+0.028}_{-0.028}$} \\
\rlap{$\gamma$ (km\,s$^{-1}$)} & & \multicolumn{2}{c}{$0.796^{+0.030}_{-0.030}$} \\
\rlap{$f(M)$ ($M_\odot$)} & & \multicolumn{2}{c}{$0.0559^{+0.0012}_{-0.0011}$} \\
\rlap{$a$ (AU)} & & \multicolumn{2}{c}{$21.5^{+0.9}_{-0.8}$} \\
\rlap{$d$ (pc)} & & \multicolumn{2}{c}{$169.5^{+1.1}_{-1.1}$} \\
\rlap{$M_1$ ($M_\odot$)} & & \multicolumn{2}{c}{$3.72^{+0.52}_{-0.43}$} \\
\rlap{$M_2$ ($M_\odot$)} & & \multicolumn{2}{c}{$1.19^{+0.09}_{-0.08}$} \\
\rlap{$\delta{\rm RV}_{\rm Gaia}$ (km\,s$^{-1}$)} & & \multicolumn{2}{c}{$-0.520^{+0.079}_{-0.079}$} \\
\rlap{$\delta{\rm RV}_{\rm HERMES}$ (km\,s$^{-1}$)} & & \multicolumn{2}{c}{$-0.693^{+0.065}_{-0.064}$} \\
\rlap{$\delta{\rm RV}_{\rm APF}$ (km\,s$^{-1}$)} & & \multicolumn{2}{c}{$0.563^{+0.108}_{-0.108}$} \\
\rlap{$s$ (km\,s$^{-1}$)} & & \multicolumn{2}{c}{$0.035^{+0.021}_{-0.034}$} \\
\rlap{$\sigma_{\rm ast}$ (mas)} & & \multicolumn{2}{c}{$0.116^{+0.019}_{-0.018}$} \\
\hline
\multicolumn{4}{c}{\textit{Literature}} \\
\hline
\rlap{$T_{\rm eff,1}^{\rm spec}$ (K)} & & \multicolumn{2}{c}{$4917\pm34$} \\
\rlap{$\log g_1^{\rm spec}$} & & \multicolumn{2}{c}{$2.3$} \\
\rlap{$[{\rm Fe/H}]$} & & \multicolumn{2}{c}{$-0.05\pm0.12$} \\
\rlap{$A_V$} & & \multicolumn{2}{c}{$0$} \\
\hline
\multicolumn{4}{c}{\textit{SED}} \\
\hline
\rlap{$T_{\rm eff,1}$ (K)} & & \multicolumn{2}{c}{$4830^{+11}_{-10}$} \\
\rlap{$T_{\rm eff,2}$ (K)} & & \multicolumn{2}{c}{$6588^{+124}_{-122}$} \\
\rlap{$\log g_2$} & & \multicolumn{2}{c}{$4.27^{+0.20}_{-0.20}$} \\
\rlap{$L_1$ ($L_\odot$)} & & \multicolumn{2}{c}{$295.2^{+4.1}_{-4.1}$} \\
\rlap{$L_2$ ($L_\odot$)} & & \multicolumn{2}{c}{$1.73^{+0.13}_{-0.12}$} \\
\rlap{$L_2/L_1$} & & \multicolumn{2}{c}{$0.0059^{+0.0004}_{-0.0004}$} \\
\hline
\multicolumn{4}{c}{\textit{Masses and ages (SED + MIST)}} \\
\hline
 & All & Early CHeB & Late CHeB \\
\hline
$M_1$ ($M_\odot$) & $3.50^{+0.10}_{-0.03}$ & $3.60^{+0.02}_{-0.04}$ & $3.48^{+0.04}_{-0.02}$ \\
Age (Myr) & $275^{+19}_{-35}$ & $241^{+11}_{-5}$ & $288^{+7}_{-18}$ \\
$M_2$ ($M_\odot$) & $1.17^{+0.02}_{-0.02}$ & $1.17^{+0.02}_{-0.02}$ & $1.17^{+0.02}_{-0.02}$ \\
\enddata
\end{deluxetable}

\section{Spectral Energy Distribution} \label{sec:sed}

We jointly model the broadband photometry and the $V$- and $R$-band flux ratios to characterize the binary components. We retrieve the Galaxy Evolution Explorer \citep[GALEX,][]{Bianchi11} ultraviolet (UV) magnitudes, the \Gaia{} synthetic photometry catalog \citep[GSPC,][]{GaiaCollab23} optical magnitudes, and the Wide-field Infrared Survey Explorer \citep[WISE,][]{Cutri12} infrared (IR) magnitudes. We do not use the Two Micron All Sky Survey (2MASS) IR photometry \citep{Cutri03} because it is flagged as poor quality with flags of D, C, and D for $J$, $H$, and $K_s$ band magnitudes, respectively. Likewise, we only include the $W3$ and $W4$ magnitudes because the $W1$ and $W2$ band photometry is saturated. Finally, for the UV magnitudes, we inflate the uncertainties in the far-ultraviolet (FUV) and near-ultraviolet (NUV) to be $\sigma = 0.5$ and $0.3$~mag, respectively. For the former, this is because the model atmospheres we use below do not include possible chromospheric emission from the red giant. 56~UMa is brighter than $\rm{NUV}\approx 15$, where the detector begins to saturate, so we inflate the error bar to $0.3$~mag. For all photometry, we set an uncertainty floor of $\sigma = 0.02$~mag and use a 10\% uncertainty floor on the flux ratio uncertainties. Table \ref{tab:sed_phot} reports the photometry included in the fit. 

We model the spectral energy distribution (SED) with empirically calibrated models from the BaSeL library \citep{Lejeune97, Lejeune98} included in {\tt pystellibs}\footnote{\url{https://github.com/mfouesneau/pystellibs}}. We use {\tt emcee} to sample over the effective temperatures ($T_{\rm{eff},1}$ and $T_{\rm{eff},2}$), the surface gravities ($\log g_1$ and $\log g_2$), total luminosity ($\log(L_1 + L_2)$), luminosity ratio ($L_2 / L_1$), and the distance ($d$). We use Gaussian priors on the effective temperature and surface gravity of the primary from the spectroscopic values reported in \citetalias{Escorza23}, which are reported in Table \ref{tab:system_parameters} with widths of $\sigma = 100$~K for the temperature and $\sigma = 0.01$ for the surface gravity. The latter is effectively fixed since the photometry weakly constrains the surface gravity. We use a broader prior on the surface gravity of the secondary $\mathcal{N}(4.3, 0.2)$ because we do not have the spectroscopic constraint, and a uniform prior on the effective temperature of the secondary. We also fix the metallicity at the spectroscopic $\rm{[Fe/H]} = -0.05$ and use $A_V = 0$ based on three-dimensional dust maps \citep{Bovy16, Drimmel03, Marshall06, Green19}. Finally, we use a prior on the distance from the posterior on the distance in \S\ref{sec:orbit}. 

\begin{figure*}
    \centering
    \includegraphics[width=\linewidth]{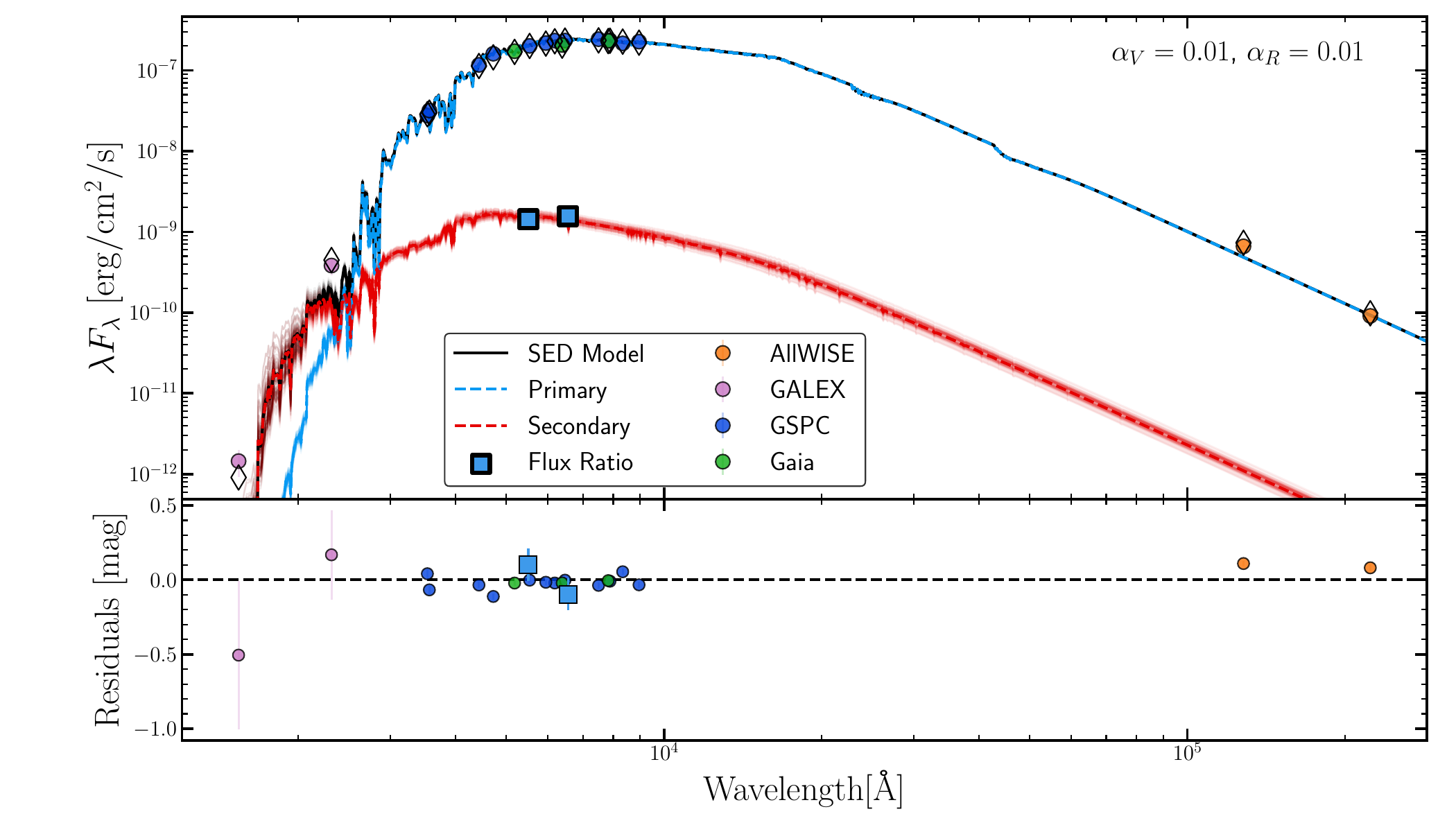}
    \caption{Spectral energy distribution models of the broadband photometry (circles) and the SHARK-VIS flux ratios (squares). The open diamonds show the predicted bandpass-integrated fluxes for the SED model, and the lower panel shows the magnitude residuals.}
    \label{fig:sed_fit}
\end{figure*}

We use 32 walkers and run MCMC for $10{,}000$ iterations, discarding the first 1000 as burn-in. The resulting chains have $\hat{R} < 1.01$ and autocorrelation times $\tau < N/100$, where $N$ is the number of post-burn-in iterations. Table \ref{tab:system_parameters} reports the median and $1\sigma$ uncertainties from the MCMC posteriors. Figure \ref{fig:sed_fit} shows the resulting SED model compared to the observed photometry. The companion is consistent with a main sequence star with $T_{\rm{eff},2} = 6600\pm120$~K and $L_2 = 1.73\pm0.13\ L_\odot$. The temperature uncertainty is large because it is primarily pinned down by the UV magnitudes and a single $V-R$ color. There are limitations in modeling both of the UV points. The NUV photometry is above the nonlinearity limit, so it is likely a lower limit. In the FUV, the model atmosphere for the red giant does not include chromospheric emission, which means the relative contributions of both stars in the FUV are poorly constrained. If there is significant chromospheric emission from the giant, we might expect the temperature of the secondary to be cooler than what we measure. This also likely affects the temperature of the giant primary, which is $T_{\rm{eff}} = 4830\pm11$~K from the SED, cooler than the spectroscopic $T_{\rm{eff}}=4920\pm30$~K reported in \citetalias{Escorza23}. 

\begin{figure*}
    \centering
    \includegraphics[width=\linewidth]{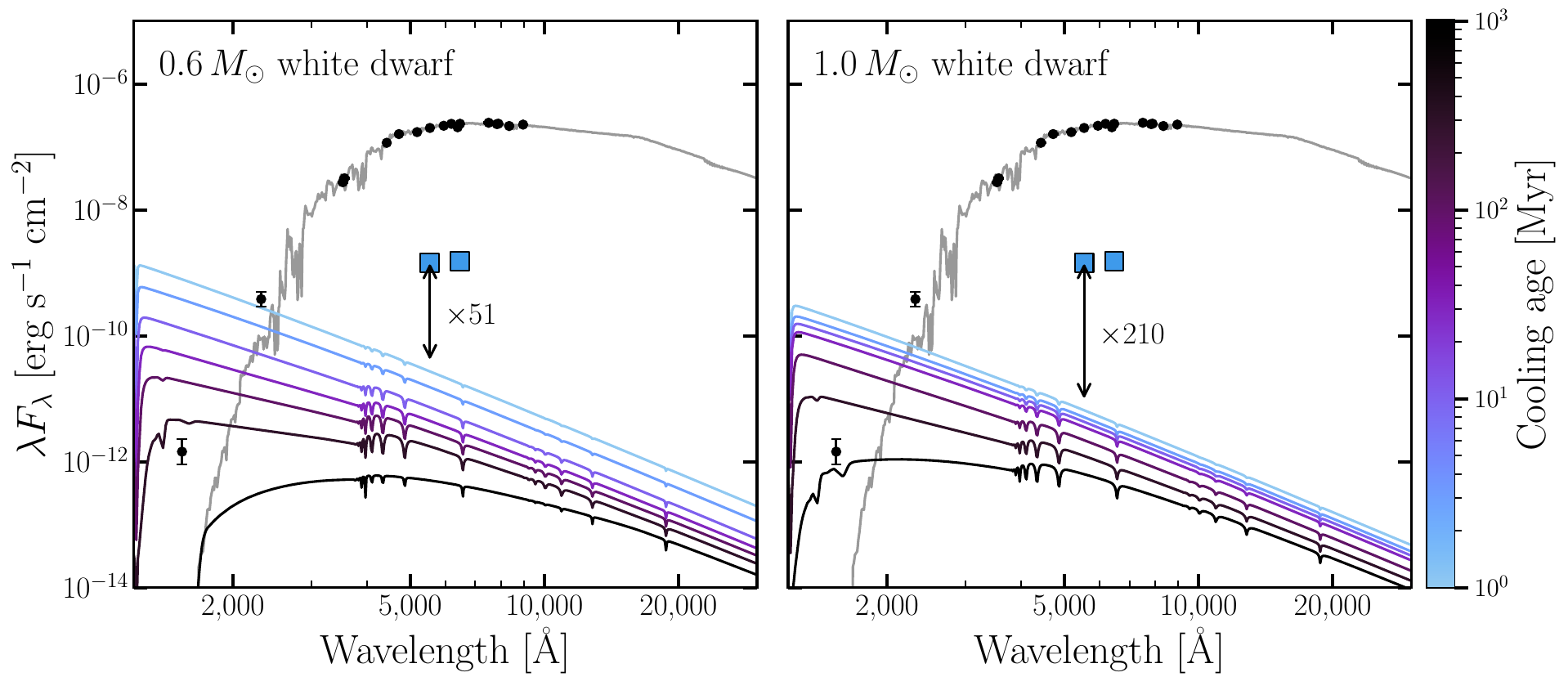}
    \caption{Comparison between the observed photometry and white dwarf SEDs for a $0.6\ M_\odot$ white dwarf (left) and $1.0\ M_\odot$ white dwarf (right). We use model atmospheres from \citet{Koester10} and cooling tracks from \citet{Bedard20}. The blue squares mark the flux of the companion given the SHARK-VIS flux ratio and $V$- and $R$-band fluxes of the giant. A single WD companion is ruled out based on the optical flux ratios.}
    \label{fig:wd_sed}
\end{figure*}

The secondary luminosity of $L_2 = 1.73\pm0.13\ L_\odot$ means that the companion cannot be a single WD at high confidence. Figure \ref{fig:wd_sed} shows $0.6\ M_\odot$ and $1.0\ M_\odot$ SED models using cooling models from \citet{Bedard20} for carbon-oxygen WDs and DA WD model atmospheres from \citet{Koester10}. A single massive WD is $>200 \times$ too faint to produce the observed optical fluxes. A WD companion would also be too bright in the FUV, except for system ages of $\sim 1$~Gyr that are greater than the age of the giant. We explore the UV limits on a WD in \S\ref{sec:wd_tertiary}. 

\renewcommand{\tablecaptiontext}{Photometry and uncertainties used in the SED fit.\label{tab:sed_phot}}
\begin{deluxetable}{llrrr}[t]
\tablecaption{\tablecaptiontext}
\tablehead{
\colhead{Band} & \colhead{Source} & \colhead{$\lambda_{\rm eff}$} & \colhead{Magnitude} & \colhead{$\sigma$} \\
\colhead{} & \colhead{} & \colhead{\AA} & \colhead{mag} & \colhead{mag}
}
\startdata
FUV & GALEX & 1539 & 19.227 & 0.500 \\
NUV & GALEX & 2316 & 12.737 & 0.300 \\
$G_{\rm BP}$ & Gaia DR3 & 5183 & 5.218 & 0.020 \\
$G$ & Gaia DR3 & 6390 & 4.726 & 0.020 \\
$G_{\rm RP}$ & Gaia DR3 & 7825 & 4.090 & 0.020 \\
$U$ & Gaia DR3 GSPC & 3531 & 6.683 & 0.028 \\
$u$ & Gaia DR3 GSPC & 3562 & 7.458 & 0.027 \\
$B$ & Gaia DR3 GSPC & 4431 & 5.945 & 0.020 \\
$g$ & Gaia DR3 GSPC & 4719 & 5.401 & 0.020 \\
$V$ & Gaia DR3 GSPC & 5537 & 4.984 & 0.020 \\
F606W & Gaia DR3 GSPC & 5947 & 4.741 & 0.020 \\
$r$ & Gaia DR3 GSPC & 6185 & 4.696 & 0.020 \\
$R_{\rm C}$ & Gaia DR3 GSPC & 6469 & 4.483 & 0.020 \\
$i$ & Gaia DR3 GSPC & 7500 & 4.443 & 0.020 \\
$I_{\rm C}$ & Gaia DR3 GSPC & 7886 & 4.017 & 0.020 \\
F814W & Gaia DR3 GSPC & 8340 & 4.018 & 0.020 \\
$z$ & Gaia DR3 GSPC & 8961 & 4.325 & 0.020 \\
$W3$ & AllWISE & 128076 & 2.761 & 0.020 \\
$W4$ & AllWISE & 223753 & 2.723 & 0.024 \\
\enddata
\end{deluxetable}

\begin{figure*}
    \centering
    \includegraphics[width=\linewidth]{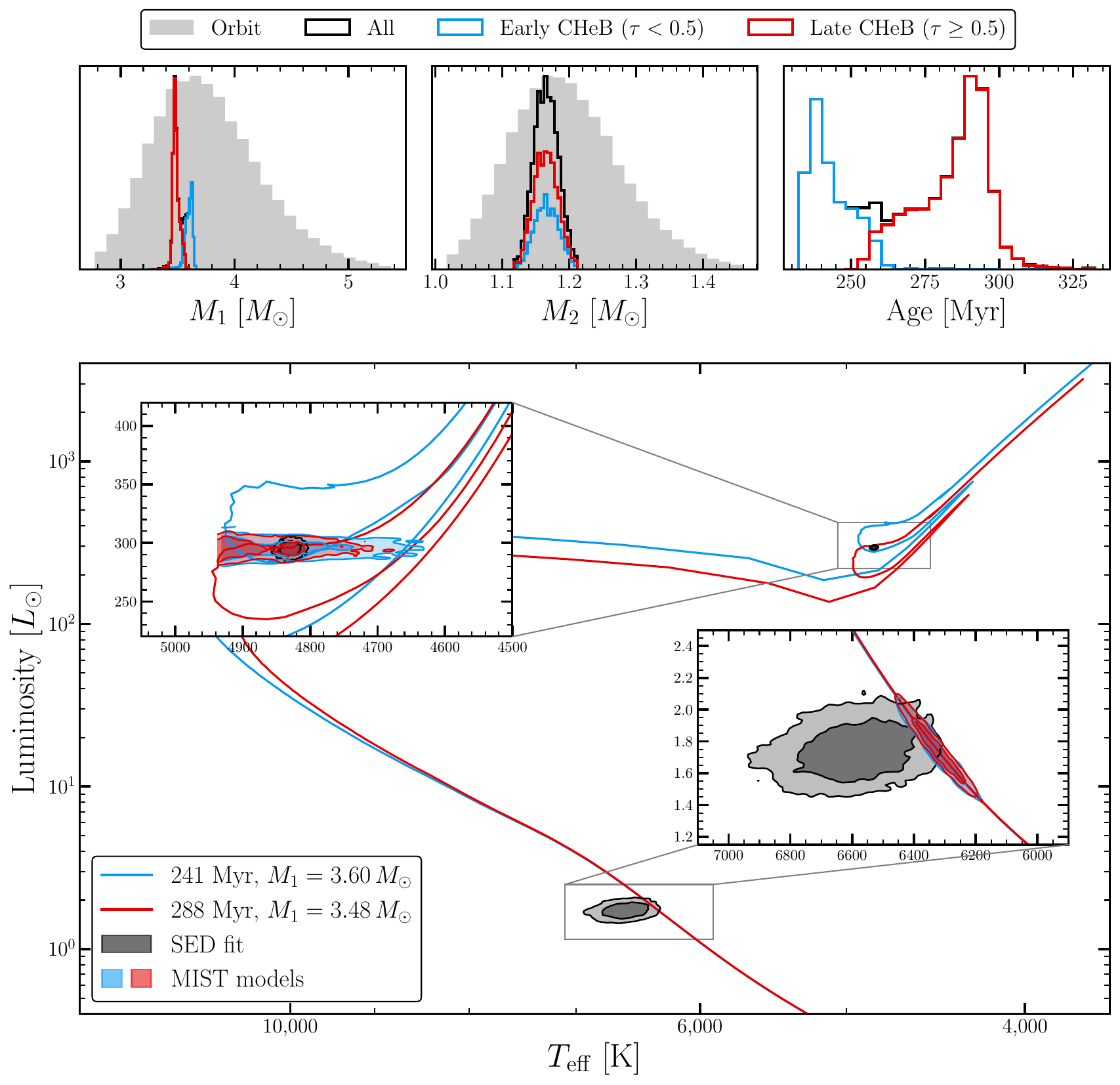}
    \caption{We use MIST evolutionary tracks to infer the binary masses and system age given the SED and orbit posteriors (top panels). The gray posteriors show the constraints from the orbit fit. We find bimodal distributions, consistent with stars early in their core-He burning stage (blue) and towards the end of the core-He burning stage (red). The bottom panel shows the posteriors on effective temperature and luminosity for both stars, again divided by these two evolutionary phases. The red and blue lines show corresponding isochrones, and the gray contours show the 68\% and 95\% regions of the SED posterior for the giant and the companion.} \label{fig:sed_hrd}
\end{figure*}

By combining the SED fit with evolutionary tracks from MESA Isochrones \& Stellar Tracks \citep[MIST,][]{Dotter16, Choi16}, we can provide an independent estimate of the component masses and estimate the age of the system.  We construct a grid of tracks in $M_1$, $M_2$, and age at $[\rm{Fe/H}] = -0.05$. The grid spans $M_1 = 2.0$--$6.0\ M_\odot$ going from the zero-age main sequence to the start of the thermally pulsing AGB phase and $M_2 = 0.9$--$1.6\ M_\odot$ going from the zero-age main sequence to the terminal-age main sequence. We then draw 5000 random samples from the SED posteriors of $L_1$, $L_2$, and $T_{\rm{eff},1}$. For each sample $i$ we assign each grid point $j$ a weight
\begin{equation}
\begin{split}
    w_{ij} \propto {} & \exp\left[-\frac{\left(T_{{\rm eff},1,j} - T_{{\rm eff},1,i}\right)^2}{2\,\sigma_{T}^2}\right] \\
    & \times \exp\left[-\frac{\left(\log L_{1,j} - \log L_{1,i}\right)^2}{2\,\sigma_{\log L_1}^2}\right] \\
    & \times \exp\left[-\frac{\left(\log L_{2,j} - \log L_{2,i}\right)^2}{2\,\sigma_{\log L_2}^2}\right].
\end{split}
\end{equation}
\noindent The $\sigma_{\log L_1}$, $\sigma_{\log L_2}$, and $\sigma_{T}$ are not the errors on the SED quantities, since the uncertainties on those parameters enter through the resampling. Instead, they reflect additional systematic uncertainties. We use $\sigma_{T} = 100$~K because of the difference between the spectroscopic and SED temperature, but find that the choice of $T_{\rm{eff}}$ uncertainty does not affect the masses and ages we derive from their posteriors. We use $\sigma_{\log L_1} = 0.004$~dex and $\sigma_{\log L_2} = 0.01$~dex, which partly reflect the grid spacing in the regions of the primary and secondary, respectively. For each sample, we then select a grid point with probability $\propto w_{ij}$, and the selected grid points form the posteriors on the masses and the system age. 

Figure \ref{fig:sed_hrd} shows the mass and age posteriors derived from the SED. We find a bimodal solution, with peaks at $M_1\approx 3.5\ M_\odot$ and $\approx 3.6\ M_\odot$, which correspond to ages of $\approx 290$~Myr and $\approx 240$~Myr, respectively. The two components of the mass and age posterior correspond to stars either early in their core-He burning stage ($\tau < 0.5$) or late in their
core-He burning stage, where $\tau$ is the fractional core-He burning lifetime. Figure \ref{fig:sed_hrd} shows that the posteriors from the MIST model agree well with the temperature and luminosity of the giant. 

The secondary luminosity from the model is also consistent with the SED results, but the MIST model predicts a star $\sim 2\sigma$ cooler than what we measure from the SED. As described above, this can likely be attributed to uncertainties in modeling the UV photometry. There is no need to invoke a close binary to explain the companion flux and mass, as is the case for some other similar systems \citep[e.g., HD~177695,][]{Rowan25}. We estimate that an equal-mass binary companion would be $\sim 13\times$ fainter than required by the optical flux ratios.

Figure \ref{fig:shark_corner} shows the masses estimated from the SED and MIST compared to the dynamical mass posteriors. We find that they are in excellent agreement, confirming that the orbit  and SED models are both consistent with a ``normal'' stellar binary. The formal uncertainties on the masses from the SED are smaller than those from the dynamical orbit fit (Table \ref{tab:system_parameters}) because we assumed a fixed metallicity for the MIST models.

\begin{figure*}
  \centering
  \setlength{\tabcolsep}{0pt}
  \begin{tabular}{@{}c@{\hspace{0.01\textwidth}}c@{}}
    \includegraphics[height=0.36\textwidth]{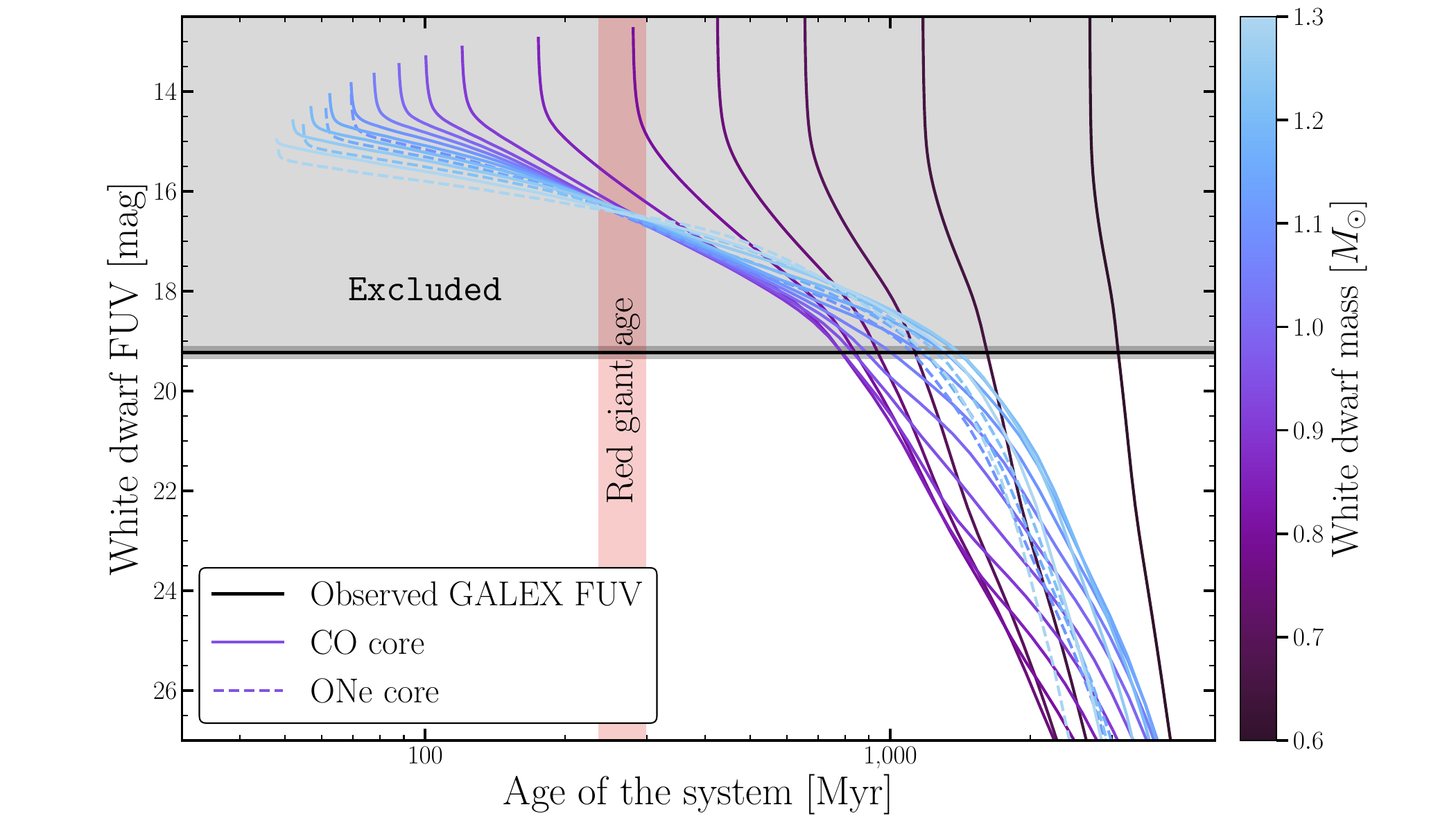} &
    \includegraphics[height=0.36\textwidth]{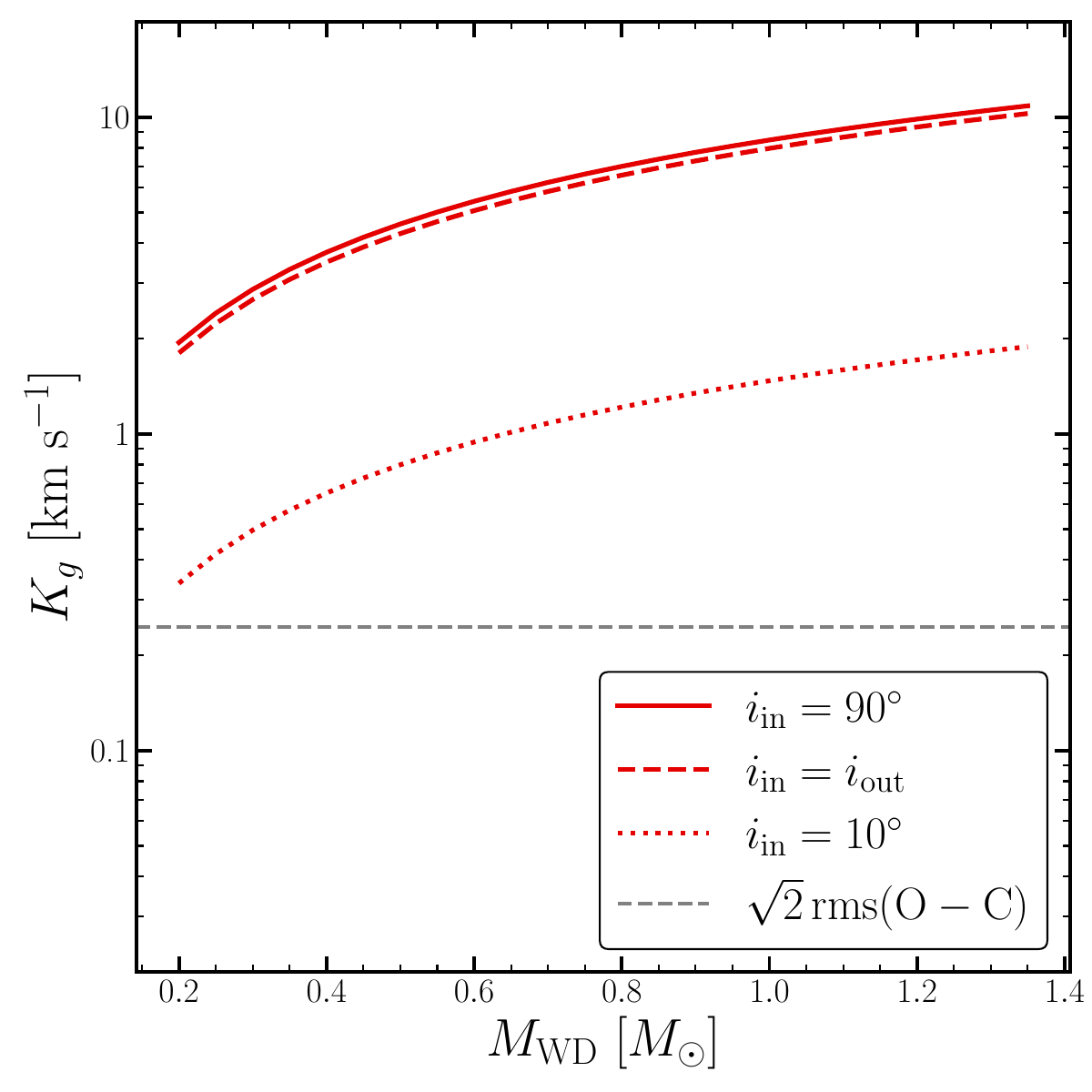} \\
    (a) & (b)
  \end{tabular}
  \caption{\textit{Left}: white dwarf FUV flux as a function of age determined using the IFMR from \citet{Cunningham24}, cooling models from \citet{Bedard20} and \citet{Camisassa19}, MIST progenitor ages from \citet{Choi16}, and WD model atmospheres from \citet{Koester10}. The observed FUV magnitude is shown as the horizontal gray band. The vertical red band shows the 5th--95th percentile age posterior from the red giant (Figure \ref{fig:sed_hrd}). In order for a WD to be consistent with the observed FUV flux, the system age would have to be $\sim 1$~Gyr, inconsistent with the age of the red giant. \textit{Right}: dynamical constraints on a close WD companion to the red giant for three different choices of inclination. We show the velocity semi-amplitude corresponding to the largest possible stable orbit. The horizontal gray line shows the scale of the RV residuals using only the measurements after $\mathrm{JD} = 2449000$. We can rule out close WD companions to the red giant with inner orbital inclinations down to a few degrees based on the RV residuals.}
  \label{fig:wd_fuv_k}
\end{figure*}

\section{Limits on a White Dwarf} \label{sec:wd_tertiary}

The orbit, SEDs, and the SHARK-VIS images are all consistent with a red giant star and a main sequence companion. A single NS or WD is ruled out as the companion in a $45$~yr orbit, and a binary companion consisting of two lower-mass stars is not able to explain the mass and photometry. However, the unusual abundance pattern of the red giant suggests some accreted $s$- and $r$-process material, which cannot come from a normal main sequence star. Here we assess the possibility that 56~UMa is a higher-order system 
with a WD. 

First, assuming that any hypothetical WD progenitor would have to have been initially more massive than the photometric primary, the WD would have to be at least $0.8\ M_\odot$ based on the initial--final mass relation \citep[IFMR,][]{Cunningham24}. The strongest limits on the presence of a WD come from the UV flux. While the NUV is saturated, the FUV is not, so any WD in the system must be consistent with the FUV magnitude. We combine MIST evolutionary tracks with the initial--final mass relation from \citet{Cunningham24}, cooling tracks from \citet{Bedard20} and \citet{Camisassa19} for carbon-oxygen (CO) and oxygen-neon (ONe) WDs, respectively, and model atmospheres for DA WDs from \citet{Koester10}. Figure \ref{fig:wd_fuv_k} shows the FUV magnitude for WDs of different masses as a function of the system age. We calculate the system age as the cooling age plus the progenitor lifetime, and mark the age inferred for the red giant found in \S\ref{sec:sed}. We find that in order for a WD to be fainter than $\rm{FUV} = 19.2$, the system must be $\sim 1$~Gyr old. This is significantly greater than the system age estimated from the red giant, which means that it is unlikely that any WD exists in this system. 

We can also consider dynamical limits on a scenario where the red giant has a closer WD companion in addition to the wide main sequence star that we resolve with SHARK-VIS. In this case, we can use the orbital stability criterion from \citet{Mardling01} to determine the requirements for a stable hypothetical triple system. Following \citet{Artigau26}, we write the stability criterion as
\begin{equation}
    a_{\mathrm{in}}^{\mathrm{max}} \simeq a_{\rm{out}} \left[ \frac{\rho^4}{C} \left(\frac{M_{\mathrm{tot}}}{M_{\rm{in}}}\right)^2\right]^{-1/5},
\end{equation}
where $a_{\rm{out}}$ and $a_{\rm{in}}$ are the semi-major axes of the outer orbit (the $\sim 45$~yr orbit) and inner orbit, respectively, $C=0.013$ is an empirically determined constant from \citet{Mardling01}, and $\rho$ is the ratio
\begin{equation} \label{eqn:rho}
    \rho(e_{\mathrm{out}}) = \frac{(1+e_{\mathrm{out}})^{1/2}}{(1-e_{\mathrm{out}})^{3/2}}.
\end{equation}
We calculate this maximum stable inner orbit varying $M_{\rm{WD}}$ and find that it increases slowly and monotonically for WDs from 2.7~au to 2.8~au across $0.6 < M_{\rm{WD}} < 1.4\ M_\odot$.

This largest allowed inner orbit then predicts a minimum observable velocity semi-amplitude for the red giant from this hypothetical companion. Figure \ref{fig:wd_fuv_k} shows this limit for three values of the orbital inclination. Except for the most face-on orbits, which are geometrically unlikely, we expect the red giant to show radial velocity variations for such a companion $> 1\ \rm{km}\ \rm{s}^{-1}$. However, such a signal can be ruled out from the archival RVs. Taking the  RVs after $\mathrm{JD} = 2449000$, before which the CAMCOR RVs have larger scatter, we find a root-mean-square scatter $\sqrt{2}\times \rm{RMS} = 0.25$~km~s$^{-1}$. It is therefore unlikely that the red giant has a close WD companion because it would be detected in the RVs. 

The alternative triple scenario, where the giant is the wide companion to an inner binary of a star and a white dwarf, is also unlikely. Such an inner binary would be dynamically stable, but inconsistent with the mass budget. Taking $M_1 = 3.5\ M_\odot$, the inner binary would have a combined mass of $1.2\ M_\odot$. Taking a minimum WD mass of $0.8\ M_\odot$ based on the initial--final mass relation \citep{Cunningham24} and the mass of the red giant, there is only $\leq 0.4\ M_\odot$ remaining for the luminous companion. The combined optical flux of this inner binary would be fainter than the SHARK-VIS companion flux by a factor of $\sim 80$. Even if the WD is less massive than expected due to mass transfer, such a system would also not be consistent with the UV emission (Figure \ref{fig:wd_fuv_k}).

\section{Discussion and Conclusions}\label{sec:discuss}

We use SHARK-VIS images of the long-period binary 56~UMa to determine the nature of the companion for the first time (Figure \ref{fig:sharkimage}). Although this was previously thought to host a neutron star or a massive white dwarf, SHARK-VIS instead reveals a main sequence companion at the expected separation. 

This companion would likely be very challenging to characterize spectroscopically. We search for spectroscopic signatures of the main sequence companion with the APF spectra using standard two-dimensional cross-correlation techniques \citep{Zucker94}. We find no evidence of the secondary, but note that the velocity separation is small ($\lesssim 5$~km/s) at the epoch of the APF observations. At $4500$~\AA{}, the flux ratio $F_2 / F_1 \sim 1\%$. The flux ratio of high-contrast binaries can be constrained by jointly modeling the astrometric and spectroscopic orbit \citep[e.g.,][]{Yamaguchi24}, but the \Gaia{} data only cover a small portion of the $\sim 45$~yr orbit, and we find that the posterior on the $G$-band flux ratio from the orbit modeling is driven by the prior. High-contrast imaging provides a rapid alternative to vetting candidate dormant compact object binary systems. The total exposure time for both bands was only one hour. But we selected only a small fraction of the best frames ($1.3\%$) for image analysis with an effective exposure time of just 10.5~s. 

We model the orbit (Figure \ref{fig:rv_orbit}) and the spectral energy distribution (Figure \ref{fig:sed_fit}), both of which are consistent with a $\simeq 1.2M_\odot$ main sequence star as the companion (Figure \ref{fig:sed_hrd}). This is inconsistent with the neutron star and massive white dwarf scenarios proposed by \citetalias{Escorza23}. We find that the optical flux ratio (Figure \ref{fig:wd_sed}), FUV flux (Figure \ref{fig:wd_fuv_k}), and dynamics place strong limits on this being a hierarchical triple system with a WD. 

This is surprising given the abundance pattern reported in \citetalias{Escorza23}. The red giant has Solar metallicity, a Solar C/O ratio, and carbon and nitrogen abundances that are consistent with a star that has undergone first dredge-up. \citetalias{Escorza23} find moderate $s$-process enhancement ($\rm{[Ba/Fe]} = 0.59 \pm 0.11$, $\rm{[La/Fe]} = 0.35\pm 0.22$ and marginal Y, Zr, Ce). They also report $r$-process enhancement ($\rm{[Eu/Fe]} = 0.23\pm0.32$, $\rm{[Gd/Fe]} = 0.35\pm0.21$, as well as Dy, Hf, Os). There is no Rb enhancement ($\rm{[Rb/Fe]} = 0.03\pm0.10$), which is produced in massive and super-AGB stars \citep{GarciaHernandez06}. However, we note that, aside from barium, these enhancements are all marginal ($<2\sigma$) and are based on a small number of lines or a single line. Even if there were a WD in the system, this mixed $s+r$ pattern is only expected from AGB pollution at low metallicity \citep{Karinkuzhi21}, while 56~UMa has Solar metallicity.

56~UMa is also found near the center of a neutral \ion{H}{1} cavity \citep{HI4PI16, Schemlz22, Verschuur23}. \citetalias{Escorza23} suggest that this may have been swept out by a core-collapse supernova, consistent with their characterization of the companion as a neutron star. However, 56~UMa is moving towards the center of the cavity, not away from it, as would be expected if the companion were the compact object remnant. 

The Galactic kinematics of the binary are unremarkable. We use the \Gaia{} parallaxes and proper motions and the center-of-mass velocity from the radial velocity orbit to calculate the three-dimensional space velocities of the binary. We then use the relations from \citet{Ramirez07} to calculate the thin disk, thick disk, and halo membership probabilities, and find that the binary is kinematically consistent with the thin disk. We use {\tt galpy} \citep{Bovy15} to integrate the orbit of the binary in a Milky Way potential. The Galactic orbit is consistent with a near-circular orbit with $R\approx 8$~kpc that extends $\sim 150$~pc from the Galactic midplane. 

56~UMa joins a rare class of Ba-enhanced stars without detected WD companions \citep{Jorissen19, Escorza19, Escorza23, Yang26}. These canonical Ba stars are often assumed to have undetected WDs, and some have a UV excess consistent with a WD. In the case of 56~UMa, SHARK-VIS reveals a main sequence companion, and the FUV magnitude and system age leave little room for a hidden WD companion. Adaptive-optics-fed spectrographs, such as iLocater on LBT \citep{Crepp16, Crass22}, may be able to measure the spectrum of the secondary both to confirm its spectral type and to search for similar evidence of $s$- and $r$-process enhancement.



\begin{acknowledgments}
DMR is supported by NASA Hubble Fellowship grant HST-HF2-51588.001-A awarded by the Space Telescope Science Institute, which is operated by the Association of Universities for Research in Astronomy, Inc., for NASA, under contract NAS5-26555. CSK is supported by NSF grants AST-2307385 and 2407206. The SHARK-VIS team acknowledges with thanks the LBT crew and the LBT AO and telescope operators for their invaluable help and support during the observations. DF acknowledges financial contributions from the INAF GO grant678 ``GO SHARK!''. This work has benefited from using Claude Code for code development. 

The LBT is an international collaboration among institutions in the United States and Europe. At the time data were acquired for this research, LBT Corporation Members were the University of Arizona on behalf of the Arizona Board of Regents; Istituto Nazionale di Astrofisica, Italy; and The Ohio State University, representing The Ohio State University, University of Notre Dame, University of Minnesota, and University of Virginia.  This research used the facilities of the Italian Center for Astronomical Archives (IA2) operated by INAF at the Astronomical Observatory of Trieste.  Observations have benefited from the use of ALTA Center (alta.arcetri.inaf.it) forecasts performed with the Astro-Meso-Nh model. Initialization data of the ALTA automatic forecast system come from the General Circulation Model (HRES) of the European Centre for Medium Range Weather Forecasts.

This work has made use of data from the European Space Agency (ESA) mission {\it Gaia} (\url{https://www.cosmos.esa.int/gaia}), processed by the {\it Gaia} Data Processing and Analysis Consortium (DPAC, \url{https://www.cosmos.esa.int/web/gaia/dpac/consortium}). Funding for the DPAC has been provided by national institutions, in particular the institutions participating in the {\it Gaia} Multilateral Agreement.

\end{acknowledgments}





\bibliography{main}{}
\bibliographystyle{aasjournalv7}



\end{document}